\documentclass[a4paper,11pt]{article}
\usepackage{pos}
\usepackage{bbm}
\usepackage[nameinlink]{cleveref}
\usepackage{multicol}

\graphicspath{{Figures/}}

\newcommand{\dd}{\mathrm{d}}
\newcommand{\Kf}{f}                    
\newcommand{\mpar}{m_\parallel}
\newcommand{\mperp}{m_\perp}

\title{Convexity restoration from perturbation theory}

\author*[a]{\'Alvaro Pastor-Guti\'errez}
\affiliation[a]{RIKEN Center for Interdisciplinary Theoretical and Mathematical Sciences (iTHEMS),\\
  RIKEN, Wako 351-0198, Japan}
\author[b,c]{Alessandro Codello}
\affiliation[b]{DSMN, Ca' Foscari University of Venice, Via Torino 155, 30172 - Venice, Italy}
\affiliation[c]{IFFI, Facultad de Ingenier\'ia, Universidad de la Rep\'ublica, J.~H.~y Reissig 565, 11000 Montevideo, Uruguay}
\emailAdd{alvaro.pastor@riken.jp}
\emailAdd{alessandro.codello@unive.it}

\abstract{
The effective potential is a convex function of the field, a property that follows from its definition as a Legendre transform. Its derivation from standard perturbation theory is, however, less clear and convexity is commonly attributed to genuinely non-perturbative effects. We show how convexity can be recovered within one-loop perturbation theory in dimensional regularisation (DR), provided that the poles in all critical dimensions are summed and the beta function is RG improved. This procedure is the basis of the recently proposed functional DR scheme. We study the deep-infrared scaling of the resulting flow and compare it with results from the Functional Renormalisation Group. Between the coexisting minima, the pole at the working dimension alone is only marginal, at least one pole from a higher dimension is needed for a power-law approach to convexity and only the full resummation lets the massive modes decouple. Finally, we discuss the connection between these corrections and physical properties in the near-macroscopic limit.
}

\FullConference{13th International Conference on the Exact Renormalization Group (ERG2026)\\
1-5 September 2026\\
University of Sussex, UK\\}

\begin{document}
\maketitle

\section{Introduction}\label{sec:introduction}
The convexity of the effective potential is not merely a formal consequence of its definition as a Legendre transform. It reflects inhomogeneous configurations interpolating between degenerate minima, as described by the Maxwell construction~\cite{Symanzik:1969ek,Alexandre:2012ht}. While this information is thought to be encoded in the potential evaluated on homogeneous fields, its derivation within common perturbative approaches remains obscure and it is often regarded as a genuinely non-perturbative feature. The Functional Renormalisation Group (FRG) is well known to recover convexity in the macroscopic limit~\cite{Alexandre:1998ts,Litim:2006nn,Wetterich:1991be,Tetradis:1992qt,Borchardt:2016xju}, and proper-time flows produce convex hulls~\cite{Abel:2023ieo}. Convex potentials have also been obtained without an RG, by summing over the degenerate minima in a finite volume~\cite{Cooper:1983cd} or from the constraint effective potential~\cite{ORaifeartaigh:1986axd}, in both cases by going beyond the loop expansion around a single homogeneous background. Which ingredients of perturbation theory around such a background are necessary to reproduce convexity is, however, not clear.

In this contribution, which grew out of discussions during and after the conference, we address this question starting from one-loop perturbation theory in dimensional regularisation (DR)~\cite{tHooft:1972tcz}. We employ the recently proposed Functional Dimensional Regularisation (FDR)~\cite{Beretta:2026zcy,Beretta:2026ens}, in which the beta functions include the universal contributions from the poles in all critical dimensions and therefore corrections beyond the logarithmic ones. We show that the RG-improved FDR flow restores convexity and, from the infrared (IR) scaling, find that corrections from the poles away from the working dimension are essential for the power-law approach to convexity. We close with a comment on their relevance for near-macroscopic properties such as precondensation~\cite{Pastor-Gutierrez:2026rsy}, the subject of the original talk.

\section{Perturbative FDR flow of the effective potential}\label{sec:FDR}
We consider an $O(N)$-symmetric scalar theory in $d$ Euclidean dimensions with potential $U(\rho)$, $\rho=\phi^2/2$. The one-loop contribution to the effective potential reads
\begin{align}\label{eq:U1loop}
U_{1\text{-loop}}&=\frac12\int\!\frac{\dd^dq}{(2\pi)^d}\Big[\ln\!\big(q^2+\mpar^2\big)+(N-1)\ln\!\big(q^2+\mperp^2\big)\Big]\notag\\
&=-\frac{\Gamma(-d/2)}{2\,(4\pi)^{d/2}}\Big[(\mpar^2)^{d/2}+(N-1)(\mperp^2)^{d/2}\Big]\,,
\end{align}
where $\mpar^2=U'+2\rho U''$ and $\mperp^2=U'$ are the tree-level masses of the radial and Goldstone modes, and primes denote $\rho$-derivatives. The Gamma function has simple poles at all even dimensions $d_c=2k$, $k\in\mathbb{N}_0$. Setting $d=2k+2\varepsilon$, subtracting the pole in the minimal scheme and imposing that the bare potential $\mu^{2\varepsilon}(U+U_{\rm ct})$, with $U_{\rm ct}$ the counterterm, is independent of the scale, we find the one-loop beta function $\beta_U=\mu\,\partial_\mu U$ associated with the critical dimension $d_c=2k$,
\begin{align}\label{eq:betaDR}
\beta_U^{\rm DR}(d_c=2k)=\frac{(-1)^k}{k!\,(4\pi)^k}\Big[(\mpar^2)^k+(N-1)(\mperp^2)^k\Big]\,.
\end{align}
Standard DR evaluates \eqref{eq:betaDR} at $d_c=d$ only, which for $d=4$ and $N=1$ yields the familiar running $\beta_U=m^4/(32\pi^2)$ and the logarithmic Coleman--Weinberg corrections. Instead, FDR defines the beta function in dimension $d$ by summing the universal contributions from all critical dimensions~\cite{Beretta:2026zcy,Beretta:2026ens},
\begin{align}\label{eq:betaFDR}
\beta_U^{\rm FDR}(d)=\sum_{d_c}\mu^{\,d-d_c}\,\beta_U^{\rm DR}(d_c)\,.
\end{align}
The poles with $d_c<d$ generate power-law running, in spirit similar to power-divergence subtraction schemes~\cite{Kaplan:1998tg,Phillips:1998uy,Jack:1990pz,Jones:2013aua}, while those with $d_c>d$ generate the mass-dependent threshold behaviour, see also~\cite{Kluth:2026djl}. Inserting \eqref{eq:betaDR} into \eqref{eq:betaFDR}, the sum over $k$ exponentiates,
\begin{align}\label{eq:betaFDRU}
\beta^{\rm FDR}_U=\mu^d\Big[\Kf(w_\parallel)+(N-1)\,\Kf(w_\perp)\Big]\,,\qquad \Kf(w)=e^{-w}\,,\qquad w_{\parallel,\perp}=\frac{m_{\parallel,\perp}^2}{4\pi\mu^2}\,.
\end{align}
The truncation of the sum at $k\leq p$ defines the polynomial kernels
\begin{align}\label{eq:fp}
\Kf_p(w)=\sum_{k=0}^{p}\frac{(-w)^k}{k!}\,,
\end{align}
which contain the poles up to $d_c=2p$, and the standard DR result in $d=4$ corresponds to the single term $k=2$.

The exponential kernel, which sums the contributions of all critical dimensions ($p\to\infty$), is well defined for all $w$, in particular for $\mu^2\ll|m^2|$, in contradistinction to the integrated one-loop potential of standard DR, whose logarithms $\ln(m^2/\mu^2)$ become complex for tachyonic masses and non-analytic at vanishing mass. In the broken phase, for instance, this non-analyticity of the massless modes leads to the \textit{Goldstone catastrophe}~\cite{Elias-Miro:2014pca,Braathen:2016cqe,Martin:2014bca}, whereas $e^{-w_\perp}$ in \eqref{eq:betaFDRU} is analytic and regular as $\mperp^2\to0$.

So far the masses are those of the tree-level potential. In the spirit of RG improvement, see e.g.~\cite{Quiros:1999jp}, we update them at each scale with the curvatures of the scale-dependent potential, $\mperp^2\to U_\mu'$ and $\mpar^2\to U'_\mu+2\rho U''_\mu$. This promotes \eqref{eq:betaFDRU} to a functional partial differential equation. With $t=\ln(\mu/\Lambda)$, where $\Lambda$ is the reference scale at which the initial potential $U_\Lambda$ is specified, it reads
\begin{align}\label{eq:flow}
\partial_t U_\mu(\rho)=\mu^d\Big[\Kf(w_\parallel)+(N-1)\,\Kf(w_\perp)\Big]\,,\qquad
w_\perp=\frac{U_\mu'}{4\pi\mu^2}\,,\qquad w_\parallel=\frac{U_\mu'+2\rho U_\mu''}{4\pi\mu^2}\,.
\end{align}
Equation~\eqref{eq:flow} has the structure of a flow in the local potential approximation (LPA). The kernel $e^{-w}$, prefactor included, coincides with that of a proper-time flow with a sharp cutoff at $s=1/(4\pi\mu^2)$~\cite{Beretta:2026ens,Liao:1994fp,Bonanno:2000yp,Mazza:2001bp,Litim:2002xm,Abel:2023ieo}, while the FRG flow with the Litim regulator~\cite{Litim:2001up} yields a similar structure with $\Kf(w)=(1+w)^{-1}$, up to a constant prefactor and the identification of the squared FRG cutoff scale with $4\pi\mu^2$. The FDR has been applied to the critical exponents of $O(N)$ models with impressively rapid and precise convergence~\cite{Beretta:2026avu}, to the Lee-Yang model~\cite{Beretta:2026fna} and to conformal minimal models~\cite{Codello:2026eom} and extends systematically beyond one loop~\cite{Codello:2026awu}. For the present discussion, we neglect the anomalous dimension and work in the LPA.

\section{Convexity restoration}\label{sec:convexity}
\begin{figure}[t]
	\centering
	\includegraphics{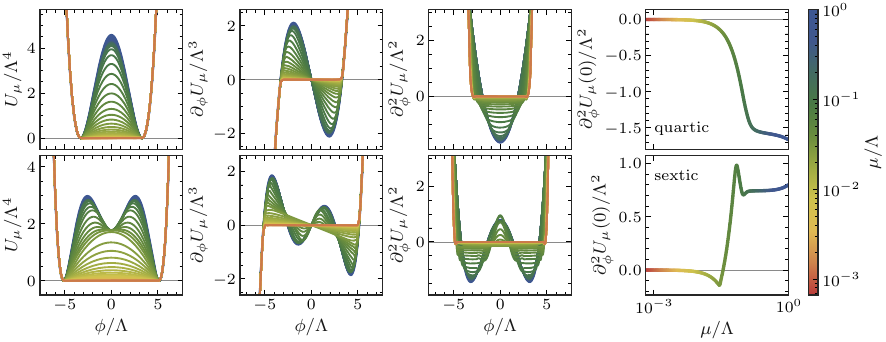}  
	\caption{FDR flow \eqref{eq:flow} for $N=4$ and $d=4$, for a quartic double-well potential (top) and a sextic potential with a false vacuum at the origin (bottom). From left to right, the potential with its minimum subtracted at each scale, its first and second $\phi$-derivatives, coloured by $\mu/\Lambda$ from $\Lambda$ (blue) to the IR (red), and the curvature at the origin.}
	\label{fig:convexityrestoration}
\end{figure}

In \Cref{fig:convexityrestoration} we show the flow \eqref{eq:flow}, integrated with the method of lines, for a double-well $\phi^4$ potential and a $\phi^6$ potential with a false vacuum. In both cases the potential develops a flat inner region, $\rho<\rho_0$ with $\rho_0$ the running minimum, while the outer region $\rho>\rho_0$ freezes. The curvature at the origin, which in the sextic case  is initially positive and turns negative along the flow, approaches zero from below, so that convexity is restored as an IR-attractive solution and the false vacuum is absorbed in the convex hull.

The mechanism follows from the stability of \eqref{eq:flow}. Linearising around a solution, $U_\mu\to U_\mu+\delta U$, gives $\partial_t\delta U=(2\rho\mu^{d-2}/4\pi)\,\Kf'(w_\parallel)\,\delta U''+\dots$, with $\Kf'=\dd\Kf/\dd w$. Integrated towards the IR, this is a well-posed heat equation for $\Kf'(w_\parallel)<0$ and small perturbations are smoothed out. For kernels such as $e^{-w}$ or the Litim one, the fluctuations decouple in the outer region, $w\gg1$, while in the inner region, $w_\perp<0$, the kernel grows at a rate that decides whether and how the curvature vanishes.

To quantify the growth, we parametrise the curvature at the origin by $w_0=U_\mu'(0)/(4\pi\mu^2)<0$ and denote the IR exponent by $\theta=\dd\ln|U_\mu'(0)|/\dd\ln\mu$. The potential difference across the inner region, $\Delta U_\mu=U_\mu(\rho_0)-U_\mu(0)=\int_0^{\rho_0}\dd\rho\,U_\mu'\equiv\kappa\rho_0U_\mu'(0)$, defines a profile factor $\kappa>0$, with $\kappa=1$ for a flat $U_\mu'$. At $\rho_0$ the Goldstone modes are massless, $\Kf(w_\perp)=1$ and the radial mode decouples in the IR. Assuming that the inner region dominates, $\Kf(w_0)\gg1$, we find $\partial_t\Delta U_\mu\simeq-N\mu^d\Kf(w_0)$ and the definition of $\kappa$ gives $\partial_t\Delta U_\mu\simeq4\pi\kappa\theta\rho_0\mu^2w_0$ for slowly running $\rho_0$ and $\kappa$. Equating both leads us to the master equation
\begin{align}\label{eq:master}
N\,\Kf(w_0)=\kappa\theta\;\frac{4\pi\rho_0}{\mu^{d-2}}\,|w_0|\,,
\qquad\text{equivalent to}\qquad
U_\mu'(0)=-\frac{16\pi^2\kappa\theta\,\rho_0}{N}\,\mu^{4-d}\,\frac{w_0^2}{\Kf(w_0)}\,.
\end{align}
Towards the IR, the ratio $4\pi\rho_0/\mu^{d-2}$ diverges for $d>2$, as the condensate dominates over the Goldstone fluctuations, whose phase space scales as $\mu^{d-2}$. For $d>2$, $w_0$ is thus driven to the region where $\Kf(w_0)/|w_0|\to\infty$ as $\mu\to0$, while for $d\leq2$ the ratio does not grow, which heuristically reflects the Coleman-Mermin-Wagner theorem~\cite{Mermin:1966fe,Hohenberg:1967zz,Coleman:1973ci}.

For the \textit{Litim kernel},  \eqref{eq:master} is solved by $w_0$ approaching the threshold pole at $w=-1$ as $w_0\simeq-1+N\mu^{d-2}/(8\pi\rho_0)$, with $\kappa=1$ and $\theta=2$. In $d=4$ this gives $U_\mu'(0)=-4\pi\mu^2+N\mu^4/(2\rho_0)+\dots$, where the $\mu^4$ coefficient depends on the normalisation of the flow, and the leading term is the known FRG result, in which the curvature at the origin approaches minus the squared cutoff scale~\cite{Tetradis:1992qt,Litim:2006nn,Borchardt:2016xju}. For the \textit{FDR kernel}, there is no pole and $|w_0|$ grows without bound. The profile is again flat up to corrections of order $1/|w_0|$, and inserting $\Kf(w_0)=e^{y}$ with $y=-w_0$ and $\kappa\theta=2$ into \eqref{eq:master}, its logarithm reads $y-\ln y=\ln[8\pi\rho_0/(N\mu^{d-2})]$. Solving iteratively for large $y$ in $d=4$ we find
\begin{align}\label{eq:fdr}
U_\mu'(0)\big|_{\rm FDR}\simeq-4\pi \mu^2\left[\ln\frac{8\pi\rho_0}{N \mu^2}+\ln\ln\frac{8\pi\rho_0}{N\mu^2}+\dots\right],
\end{align}
that is, a quadratic running with a logarithmic enhancement.

For the \textit{truncated polynomial kernels}~\eqref{eq:fp}, the inner region is dominated by the highest order, $\Kf_p\simeq y^p/p!$, and \eqref{eq:master} gives $y^{p-1}\propto\mu^{2-d}$ for any $N$, which fixes the exponent. The profile of $U'_\mu$ is, however, no longer flat and to obtain it together with $\kappa$ we consider the large-$N$ limit, where only the Goldstone term survives and the $\rho$-derivative of \eqref{eq:flow} reads $\partial_tU_\mu'=(N\mu^{d-2}/4\pi)\,\Kf'(w_\perp)\,\partial_\rho U_\mu'$. This is a transport equation, in which the flow does not change the values of the curvature but moves them along $\rho$. The path $\rho(\mu)$ followed by a given value $U'_\mu<0$ is a \textit{characteristic}. It runs towards the origin as $\mu$ is lowered with a speed set by the kernel $\dd\rho/\dd t=(N\mu^{d-2}/4\pi)\,|\Kf'(w)|$ and integrating from $\Lambda$ to $\mu$ gives the distance travelled,
\begin{align}\label{eq:characteristics}
\rho_i-\rho(\mu)=\frac{N|U'_\mu|^{\frac{d-2}{2}}}{2(4\pi)^{d/2}}\,{\mathcal{I}_\mu[f]}\qquad \text{with}\qquad{\mathcal{I}_\mu[f]}=\int_{y_\Lambda}^{y_\mu}\!\dd y\;{|\Kf'(-y)|}\,y^{-d/2}\,,
\end{align}
where $y_\mu=|U'_\mu|/(4\pi\mu^2)$ and $\rho_i$ is the starting point. At large $N$, \eqref{eq:characteristics} contains the whole mechanism for convexity. The curvature at the origin at scale $\mu$ is the one whose characteristic has just reached $\rho=0$. Since the inner region is fed from $\rho_0$, where $U'_\mu=0$, convexity is restored if every non-vanishing curvatur e travels an arbitrarily long distance as $\mu\to0$, so that only values from closer and closer to the minimum reach the origin. This translates into the convexity criterion, $\lim_{\mu\to0}{\mathcal{I}_\mu[f]}=\infty$. For kernels which are regular for all $y$ this requires the integral to diverge as $y_\mu\to\infty$. For the Litim kernel, instead, $|\Kf'(-y)|=(1-y)^{-2}$ and the integral diverges already as $y_\mu\to1$, which reproduces $U_\mu'(0)\to-4\pi\mu^2$. At large $y$ the polynomial kernels are dominated by their highest pole and the convexity condition requires $p\geq d/2$, i.e.\ a kernel growing at least as fast as the contribution of the pole at $d_c=d$. In the inner region this pole (which gives the standard logarithmic running) is exactly marginal and a power-law approach requires at least one pole from $d_c>d$. 

The outer region imposes a different condition related to the mass-dependent character of the kernel. Each pole contributes a fixed power of $w$ without information on whether a mode is heavier or lighter than $\mu$. In standard DR in $d=4$, the RG-improved kernel $w^2/2$ is anti-diffusive for massive modes and the flow cannot be followed into the regime where the marginal behaviour would set in. Any finite number of poles remains polynomial in $w$, and only the full resummation yields a mass-dependent threshold function, $e^{-w}$, which grows for tachyonic modes and decays for massive ones. One pole from $d_c>d$ thus suffices for a power-law flattening of the inner region, while the freezing of the outer region requires all of them, since no truncation with $p\geq d/2$ lets the massive modes decouple.

Furthermore, the faster the kernel grows in the tachyonic region, the faster the transport. For $\Kf_p$ with $p>d/2$ the integral is dominated by its upper limit and the distance grows as $|U'_\mu|^{p-1}\mu^{d-2p}$. With $\rho_i\simeq\rho_0$ this gives the profile $|U'_\mu(\rho)|^{p-1}\propto \mu^{2p-d}(\rho_0-\rho)$, hence $\kappa=(p-1)/p$ and
\begin{align}\label{eq:poly}
\theta_p=({2p-d})/({p-1})\,,
\end{align}
in agreement with \eqref{eq:master}. For $d>2$, each additional pole increases the exponent, which among the polynomial kernels reaches the value $\theta=2$ of the resummed kernel only for $p\to\infty$. While for $p=d/2$ the distance grows only as $|t|$ and the case is marginal, for $p<d/2$ the distance remains finite.

\begin{figure}[t]
	\centering
	\includegraphics{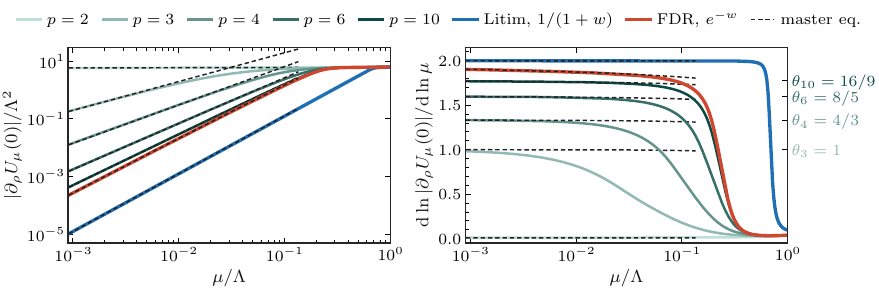}  
	\caption{Curvature at the origin, $|\partial_\rho U_\mu(0)|$ (left), and its local exponent (right) in the broken phase of the $O(4)$ model in $d=4$, from \eqref{eq:flow}, for the FDR kernel (red), the Litim kernel (blue) and the polynomial kernels $\Kf_p$ with $p=2,3,4,6,10$ (light to dark), used for $w<0$ and replaced by $e^{-w}$ for $w\geq0$. Dashed lines show \eqref{eq:master} with $\rho_0$ taken at the lowest scale. }
	\label{fig:scaling}
\end{figure}

\Cref{fig:scaling} illustrates this discussion for $N=4$ and $d=4$, using the polynomial kernels only for $w<0$ and $e^{-w}$ for $w\geq0$, since without this the flow is anti-diffusive for massive modes at even $p$ and the outer region does not freeze at odd $p$. At the lowest scales the master equation reproduces well the IR scaling of the Litim, FDR and $p\geq3$ kernels, and the local exponents for $p\geq3$ agree with $\theta_p$. Both the Litim and the FDR kernels lead to $|U'_\mu(0)|\propto\mu^2$, up to a logarithm for FDR, but they approach convexity in qualitatively different ways, through a threshold pole and through the unbounded growth of the kernel, respectively. This could matter for the physical scaling of quantities in the near-macroscopic limit.

\section{Discussion and conclusions}\label{sec:conclusions}
The convexity of the effective potential, usually regarded as a genuinely non-perturbative property, can be obtained from one-loop perturbation theory in DR once the poles in all critical dimensions are summed and the result is RG improved. If this sum is truncated, the pole at $d_c=d$ alone is only marginal, at least one pole from $d_c>d$ is needed for a power-law flattening of the inner region and only the full resummation lets the massive modes in the outer region decouple. 

The flattening of the inner region has a direct physical reading. For $\rho<\rho_0$ homogeneous configurations are not the states of lowest free energy, being unstable where the curvature is negative~\cite{Fujimoto:1982tc,Weinberg:1987vp}, and the system lowers its free energy by forming mixtures of the coexisting minima, as in the Maxwell construction~\cite{Symanzik:1969ek,Alexandre:2012ht,Alexandre:1998ts}. In a finite volume $L^d$ the cost of these mixtures vanishes only for $L\to\infty$ and, heuristically identifying $\mu\sim1/L$, the non-convexity of $U_\mu$ at finite $\mu$ measures the free-energy cost of homogeneous configurations at that scale. For a continuous symmetry this cost scales as $\rho_0/L^2$, in line with $\Delta U_\mu\propto\rho_0\mu^2$ found above, whereas the $\sigma/L$ cost of domain walls of a discrete symmetry is not reproduced by a flow without saddle points. The rate of flattening can thus be relevant for deep-IR physics such as bubble nucleation~\cite{Strumia:1998nf,Berges:2000ew}, while tunnelling and the exponential suppression of the barrier in a finite volume~\cite{Ai:2024taz,Alexandre:2022qxc,Waxman:1988ft} are expected to require going beyond the LPA~\cite{Bonanno:2022edf}.

Beyond convexity, corrections that go beyond the logarithmic ones can encode the interplay between different modes at different scales. In theories with competing bosonic and fermionic degrees of freedom, such as in the deep IR of gauge-fermion theories, a condensate can form at intermediate RG scales and be dissolved by thermal and Goldstone fluctuations in the IR, a phenomenon called precondensation~\cite{Pastor-Gutierrez:2026rsy,Tolosa-Simeon:2025fot,Boettcher:2012cm,Diehl:2007th}. It is driven by threshold effects in the off-shell dynamics to which a purely logarithmic running is blind, and which the resummed FDR kernel or the FRG capture. A similar interplay at the level of these corrections can affect the phase structure of a theory~\cite{Garces:2025rgn,Goertz:2023pvn} and is related to phenomena such as the persistence of symmetry breaking at high temperatures~\cite{Weinberg:1974hy,Meade:2018saz,Hawashin:2024dpp} or the existence of non-trivial UV fixed points~\cite{Cresswell-Hogg:2026jpe,Kluth:2024lar}. 

With this discussion we want to emphasise that power-law corrections are generally relevant for physical properties and that their inclusion requires going beyond standard DR.

\acknowledgments
APG would like to thank Antoine Diez and Satoshi Iso for discussions and very useful suggestions on how to tackle the scaling to convexity of general kernels. APG is supported by the RIKEN Special Postdoctoral Researcher (SPDR) Program and the RIKEN Incentive Research Grant.

\bibliographystyle{unsrt_doi}
\bibliography{references}

\end{document}